\documentclass[12pt,a4paper]{article}
\usepackage{a4wide}
\usepackage{orcidlink}
\usepackage{graphicx}
\usepackage{amsmath}
\numberwithin{equation}{section}
\allowdisplaybreaks[1] % allows pagebreaks in align environment add [1],...,[4] 
\usepackage{hyperref}
\usepackage[capitalize]{cleveref}
\newcommand{\trace}[1]{\left\langle #1 \right\rangle}
\newcommand{\lag}{\mathcal{L}}
\newcommand{\order}[1]{\ensuremath{\mathcal{O}\left(#1\right)}}

\begin{document}

\begin{titlepage}
\begin{flushright}
%LU TP xx-xx\\
%arXiv:yymm.nnnnn [hep-ph]\\
December 2026
\end{flushright}
\vfill
\begin{center}
{\Large\bf Vector and Scalar Two-point Functions at\\[2mm] Three Loops in Chiral Perturbation Theory}
\vfill
{\bf Johan Bijnens$^{\orcidlink{0000-0002-1618-2844}\dagger}$}\\[0.3cm]
{Division of Particle and Nuclear Physics, Department of Physics,\\Lund University,
Box 118, SE 221-00 Lund, Sweden}
\end{center}
\vfill
\begin{abstract}
The vector and scalar two-point functions are calculated in two-flavour Chiral perturbation Theory to three-loop order. For the vector two-point function the result of \cite{Lellouch:2025rnz} is reproduced. The scalar two-point function is new. Renormalization, $\mu$-dependence and Weinberg consistency relations are discussed at the three-loop level. 
\end{abstract}
\vfill
%{\bf PACS:}
%\vfill
{\footnotesize\noindent $^\dagger$ Email: johan.bijnens@fysik.lu.se}
\end{titlepage}
%%%%%%%%%%%%%%%%%%%%%%%%%%%%%%%%%%%%%%%%%%%%%%%%%%%%%%%%%%%%%%%%%%%%%%%%%%%%%%%%%%%%%%%%%%%%%%%%%%%%%%
\section{Introduction}

Chiral Perturbation Theory (ChPT) \cite{Weinberg:1978kz,Gasser:1983yg,Gasser:1984gg} is the effective field theory of the strong interaction at low energies. It has been used for many purposes, a recent review and introduction are the lectures \cite{Pich:2018ltt}. Recently in the context of the hadronic vacuum polarization contribution to the muon anomalous magnetic moment the calculation of the relevant vector two-point function has been pushed to three-loop order \cite{Lellouch:2025rnz,Lellouch:2026xdr}. Relevant background can be found in the first of those papers. Given the complexity of that calculation an independent check is desirable. That is the main purpose of this paper. In addition we have calculated the scalar two-point functions.

The main object we deal with is the vector two-point function
\begin{align}
\label{eq:defVtwopoint}  
  i\int d^4 e^{i q\cdot x}\langle 0 \vert T V^k_\mu(x) V^l_\nu(0) \vert 0\rangle &= (q_\mu q_\nu-g_{\mu\nu }q^2)\Pi^{kl}_V(q^2)\,,
\end{align}
with $k,l=0,4$ and $T$ denoting time-ordering.
For the currents we use with $q^T = \begin{pmatrix}u & d\end{pmatrix}$ ($i,j=1,3$)
\begin{align}
\label{eq:defV}  
V^i_\mu &= \bar q \dfrac{1}{\sqrt2}\tau^i \gamma_\mu q\,,&  V^0_\mu &= \bar q \gamma_\mu q\,, 
\end{align}
with $\tau_i$ the usual Pauli matrices.
The electromagnetic current then becomes
\begin{align}
  J_\mu = \dfrac{e}{\sqrt2} V^3_\mu + \dfrac{e}{6}V^0_\mu\,.
\end{align}
Because of isospin we have
\begin{align}
\Pi^{ij}_V(q^2) &=  \delta^{ij}\Pi^{I=1}_V(q^2)\,,& \Pi^{00}_V(q^2) &= \Pi^{I=0}_V(q^2)& \Pi^{0i}_V(q^2) &= 0\,.
\end{align}

The scalar two-point functions are defined similarly
\begin{align}
  \label{eq:defStwopoint}
  i\int d^4 e^{i q\cdot x}\langle 0 \vert T S^k(x) S^l(0) \vert 0\rangle &= \Pi^{kl}_S(q^2)\,,
\end{align}
with $k,l=0,4$.
For the currents we use
\begin{align}
\label{eq:defS}  
S^i_\mu &= \bar q \dfrac{1}{\sqrt2}\tau^i q\,,&  V^0_\mu &= \bar q q\,.
\end{align}
Because of isospin we have again
\begin{align}
\Pi^{ij}_S(q^2) &=  \delta^{ij}\Pi^{I=1}_S(q^2)\,,& \Pi^{00}_S(q^2) &= \Pi^{I=0}(q^2)& \Pi^{0i}_S(q^2) &= 0\,.
\end{align}
We have calculated these two-point function to three-loops in ChPT using the irreducible three-loop integrals as calculated in \cite{Lellouch:2025rnz,Lellouch:2026xdr}. All other work has been done independently with our own implementation of the Lagrangians and all the Feynman diagrams. The Feynman diagrams have been constructed by hand as well as generated by the \texttt{grc} diagram generator \cite{Kaneko:1994fd}. The drawings have been made using axodraw \cite{Vermaseren:1994je}. The vertices and diagrams have been programmed using FORM 5.0 \cite{Vermaseren:2000nd,Kuipers:2012rf,Davies:2026cci} using a generalization of the programs used in our earlier work, see e.g. \cite{Bijnens:2017wba}. In \cref{sec:chpt} we introduce ChPT and the notation used for the various couplings constants appearing, labelled as parameters or low-energy-constants (LECs). In \cref{sec:renormalization} we introduce the renormalization in ChPT up to three-loop order while \cref{sec:mudependence} discusses consistency conditions from the cancellation of nonlocal divergences, the $\mu$-dependence of the LECs and in detail why the $d\ne4$ parts of the LECs can be safely neglected\footnote{This was known but has been explicitly extended to three-loop order here.}.
\Cref{sec:vectorsinglet} discusses the vector singlet case $V^0_\mu$ and the type of terms that can be added.
The needed integrals are defined in \cref{sec:integrals}. Many well known, the new three-loop integrals are taken from \cite{Lellouch:2025rnz}. The, by now standard, reduction to master integrals using integration-by-parts (IBP) relations with the Laporta method \cite{Laporta:2004rb} has been used with the implementation in Kira 3.1 \cite{Maierhofer:2017gsa,Lange:2025fba}. The analytical results are given in \cref{sec:results}. A short conclusion is given in \cref{sec:conclusions}.

%%%%%%%%%%%%%%%%%%%%%%%%%%%%%%%%%%%%%%%%%%%%%%%%%%%%%%%%%%%%%%%%%%%%%%%%%%%%%%%%%%%%%%%%%%%%%%%%%%%%%%%
\section{Chiral Perturbation Theory}
\label{sec:chpt}

Chiral Perturbation Theory was started in earnest by the classic papers \cite{Weinberg:1978kz,Gasser:1983yg,Gasser:1984gg}. In these papers different notations were used for the mesons. In \cite{Gasser:1983yg} a parametrization appropriate for $SO(4)/SO(3)$ was used in terms of a four vector $\Phi$ transforming under $g\in SO(4)$ as $\Phi\to g\Phi$. In \cite{Gasser:1984gg} a notation based on $SU(N)\times SU(N)/SU(N)\sim SU(N)$ was used with the mesons in a unitary matrix $U$ transforming as $U\to g_R U g_L^\dagger$ for $(g_L,g_R)\in SU(N)_L\times SU(N)_R$. Finally a notation more like the general CCWZ notation was introduced in \cite{Ecker:1988te}. We will use the latter. Below we will always use $N=2$.

%%%%%%%%%%%%%%%%%%%%%%%%%%%%%%%%%%%%%%%%%%%%%%%%%%%%%%%%%%%%%%%%%%%%%%%%%%%%%%%%%%%%%%%%%%%%%%%%
\subsection{Lagrangians}
\label{sec:lagrangians}

In \cite{Gasser:1983yg,Gasser:1984gg} the QCD Lagrangian is extended by external matrix fields $l_\mu,r_\mu,s,p$. These allow the chiral symmetry to be made local and by taking functional derivatives of the pathintegral we can calculate Green functions of quark-bilinears. The QCD Lagrangian then becomes
\begin{align}
  \lag_{QCD} &= i \bar q_L \gamma^\mu\left(\partial_\mu-i \frac{g_S}{\sqrt2}G_\mu-i l_\mu\right)q_L+i \bar q_R \gamma^\mu\left(\partial_\mu-i \frac{g_S}{\sqrt2}G_\mu-i r_\mu\right)q_R-\bar q s q
  \nonumber\\&+i\bar q \gamma_5 q-\frac{1}{4} \mathrm{tr}{G_{\mu\nu}G^{\mu\nu}}\,.
\end{align}
The transformations under chiral symmetry are
\begin{align}
q_{L,R}\equiv \begin{pmatrix} u_{L,R} \\ d_{L,R}\end{pmatrix}& \to g_{L,R} q_{L,R}\,,
\nonumber\\
l_\mu= v_\mu-a_\mu &\to g_L l_\mu g_L^\dagger-i\partial_\mu g_L g_L^\dagger\,,
\nonumber\\
r_\mu= v_\mu+a_\mu &\to g_R r_\mu g_R^\dagger-i\partial_\mu g_R g_R^\dagger\,,
\nonumber\\
\chi\equiv 2B\left(s+ip\right)&\to g_R\chi g_L^\dagger\,,
\nonumber\\
F_{L\mu\nu}\equiv \partial_\mu l_\nu-\partial_\nu l_\mu-i\left[l_\mu,l_\nu\right]&\to g_L F_{L\mu\nu} g_L^\dagger\,,
\nonumber\\
F_{R\mu\nu}\equiv \partial_\mu r_\nu-\partial_\nu r_\mu-i\left[r_\mu,r_\nu\right]&\to g_R F_{R\mu\nu} g_R^\dagger\,.
\end{align}
Covariant derivatives are defined by
\begin{align}
 D_\mu \chi = \partial\chi-i r_\mu\chi+i\chi l_\mu &\to g_R D_\mu\chi g_L^\dagger,
 \nonumber\\
 D_\rho F_{L\mu\nu}  = \partial_\rho F_{L\mu\nu}-i l_\rho F_{L\mu\nu}+i F_{L\mu\nu}l_\rho &\to g_L D_\rho F_{L\mu\nu}g_L^\dagger\,,
 \nonumber\\
 D_\rho F_{R\mu\nu}  = \partial_\rho F_{R\mu\nu}-i r_\rho F_{R\mu\nu}+i F_{R\mu\nu}r_\rho &\to g_R D_\rho F_{R\mu\nu}g_R^\dagger\,,
\end{align}

The pions, the pseudo-Nambu-Goldstone bosons of $SU(2)_L\times SU(2)_R/SU(2)_V$, are described by a two times two unitary matrix with determinant 1, $u$. This transforms as
\begin{align}
\label{eq:utransform}    
 u\to g_R u h(u,g_L,g_R)^\dagger = h(u,g_R,g_L) u g_L^\dagger\,.    
\end{align}
The equal sign in \cref{eq:utransform} is the definition of $h\in SU(2)_V$. In the remainder we drop the dependence on $u,g_L,g_R$.
Using this we can define objects that all transform as $X\to h X h^\dagger$
\begin{align}
    u_\mu&= i\left[u^\dagger\left(\partial_\mu-ir_\mu\right)u- u\left(\partial_\mu-il_\mu\right)u^\dagger\right]\,
    \nonumber\\
    \chi_\pm &= u^\dagger\chi u^\dagger\pm u \chi^\dagger u
    \nonumber\\
    \chi_\pm^\mu &= u^\dagger D^\mu\chi u^\dagger\pm u D^\mu\chi^\dagger u
    \nonumber\\
    f^{\mu\nu}_\pm &= u F_L^{\mu\nu} u^\dagger\pm u^\dagger F_R^{\mu\nu} u\,.
\end{align}
We can define a covariant derivative on these objects by
\begin{align}
  \nabla_\mu X &= \partial X+\left[\Gamma_\mu,X\right]\to h \nabla_\mu X\,,  
  \nonumber\\
   \Gamma_\mu&= \frac{1}{2}\left[u^\dagger\left(\partial_\mu-ir_\mu\right)u+ u\left(\partial_\mu-il_\mu\right)u^\dagger\right]\,.
\end{align}

The lowest order Lagrangian contains two terms and is given by
\begin{align}
    \lag_2 &= \frac{F^2}{4}\trace{u_\mu u^\mu}+\frac{F^2}{4}\trace{\chi_+}\,.
\end{align}
The $p^4$ Lagrangian was derived in \cite{Gasser:1983yg} and is in our notation\footnote{In \cite{Lellouch:2025rnz} there are some mistakes in the terms involving $l_5$ and $h_2$. This only affects the expression of $\Pi_V(0)$ at order $p^4$.}
\begin{align}
 \lag_4 &= 
 \frac{l_1}{4}\trace{u_\mu u^\mu}\trace{u_\nu u^\nu}
 +\frac{l_2}{4}\trace{u_\mu u_\nu}\trace{u^\mu u^\nu}
 +\frac{l_3}{16}\trace{\chi_+}^2
 +i \frac{l_4}{4}\trace{u_\mu \chi_+^\mu}
 +\frac{l_5}{4}\trace{f_{+\mu\nu}f_+^{\mu\nu}-f_{-\mu\nu}f_-^{\mu\nu}}
 \nonumber\\&
 -\frac{l_7}{16}\trace{\chi_-}^2
 +\frac{i l_6}{2}\trace{f_{+\mu\nu}u^\mu u^\nu}
 -2\left(h_2+\frac{1}{4}l_5\right)\trace{F_{L\mu\nu}F_L^{\mu\nu}+F_{R\mu\nu}F_R^{\mu\nu}}
 \nonumber\\&
 +\frac{h_1+h_ 3}{4}\trace{\chi\chi^\dagger}
 +\frac{h_1-h_3}{8}\left(\trace{\chi}^2-\trace{\chi^2}+\trace{\chi^\dagger}^2-\trace{\chi^{\dagger2}}\right)\,.
\end{align}
The last term is fully invariant, defining $\tilde\chi = \sigma^2 \chi^T \sigma^2$ we have that $\tilde \chi\to g_R\tilde\chi g_L^\dagger $ and the extra term as written corresponds to $\trace{\tilde \chi\tilde\chi^\dagger}$ or $\det\chi+\det\chi^\dagger$. Our version also avoids the explicit equation of motion term as written in \cite{Bijnens:1999hw}.

The higher order Lagrangians we need are also known. The $p^6$ Lagrangian was derived in \cite{Bijnens:1999sh} after earlier work of \cite{Fearing:1994ga}. We label the coefficients as $c_i$. One more term was removed in \cite{Haefeli:2007ty,Bijnens:2018lez}\footnote{This explains why we have a term called $c_{57}$ in the results.}. The relevant expressions are too long to mention here but the Lagrangian at $p^6$ can be found in \cite{Bijnens:1999hw,Bijnens:1999sh}.

At order $p^8$ there are 475 terms labelled $\tilde c_i$. The expression for the Lagrangian at $p^8$ is in the supplementary material of \cite{Bijnens:2018lez}. The Lagrangians involving $\epsilon_{\mu\nu\alpha±\beta}$ or the anomalous sector are also known, the Wess-Zumino-Witten terms is the order $p^4$, the order $p^6$ can be found in \cite{Bijnens:2001bb,Ebertshauser:2001nj} and the order $p^8$ in \cite{Bijnens:2023hyv}.

The pions are written in terms of a meson matrix 
\begin{align}
  \phi &= \begin{pmatrix} \dfrac{\pi^0}{\sqrt2} & \pi^+\\ \pi^- & -\dfrac{\pi^0}{\sqrt2}\end{pmatrix}
  =\phi^i\dfrac{\tau^i}{\sqrt2}\,, 
\end{align}
where $\tau^i$ are the usual Pauli matrices. For checking our results we use two different parametrizations of $u$ in terms of $\phi$:
\begin{align}
u&=\exp\left(\dfrac{i}{\sqrt2 F}\phi\right)&& \text{and}& u&=\sqrt{1-\frac{1}{2F^2}\phi^2}+i \dfrac{1}{\sqrt2F}\phi\,. 
\end{align}
These are related by a field redefinition, the most general reparametrization freedom can be found in \cite{Bijnens:2022zsq}. The external vector field is parametrized as
\begin{align}
 v_\mu = v^0_\mu+v^i_\mu\dfrac{\tau^i}{\sqrt2}\,.
\end{align}
and the external scalar field as
\begin{align}
 s = s^0+s^i\dfrac{\tau^i}{\sqrt2}+\mathrm{diag}(m_u,m_d)\,.
\end{align}
These normalizations correspond to those in \cref{eq:defV,eq:defS}.
We work in the isospin limit $m_u=m_d=\hat m$ with the lowest-order pion mass squared $M^2=2 B \hat m$ and we denote the physical pion mass and decay constant as $M_\pi$ and $F_\pi$.

%%%%%%%%%%%%%%%%%%%%%%%%%%%%%%%%%%%%%%%%%%%%%%%%%%%%%%%%%%%%%%%%%%%%%%%%%%%%%%%%%%%%%%%%%%%%%%%%%%%%%%%%%
\subsection{Renormalization}
\label{sec:renormalization}

ChPT is an effective field theory and is thus only finite order by order in the expansion with new parameters introduced at every order. There should be no divergences that cannot be subtracted by local counterterms. All divergences can be cancelled by including counterterms in the coefficients of the various higher order Lagrangians. The cancellation of nonlocal divergences is in fact a good consistency check at two or higher loops.

The standard scheme in ChPT is a variant of the $\overline{MS}$ scheme given by the value of $c$\,.
\begin{align}
\ln c &= -\frac{1}{2}\left[\ln(4\pi)+\Gamma^\prime+1\right]
\end{align} 
It differs from standard $\overline{MS}$ by the $+1$.

To order $p^4$ the renormalization was obtained in \cite{Gasser:1983yg} and is given by
\begin{align}
\label{eq:p4renorm}    
  l_i &= \pi_{16}(c\mu)^{d-4}\left[l_i^q(\mu)+\dfrac{\gamma_i}{d-4}\right]\,,&   
  h_i &= \pi_{16}(c\mu)^{d-4}\left[h_i^q(\mu)+\dfrac{\delta_i}{d-4}\right]\,.   
\end{align}
The constants are normalized differently by factors of $\pi_{16}= 1/(16\pi^2)$ compared to the usual $l_i^r$ \cite{Bijnens:2017wba}. This allows to have these factors pulled out of the expressions in a simpler fashion. The numbers $\gamma_i$ and $\delta_i$ can be found in \cite{Gasser:1983yg}.

At two-loop order one could in principle have different variants of subtraction schemes. However, we will use the simplest generalization of \cref{eq:p4renorm}. A thorough discussion of renormalization in ChPT at two-loop order is given in \cite{Bijnens:1999hw,Bijnens:1997vq}. In particular we use
\begin{align}
\label{eq:p6renorm}    
  c_i = \frac{1}{F^2}\pi_{16}^2 (c\mu)^{2(d-4)}\left[c_i^q-\frac{\gamma_i^{(2)}}{(d-4)^2}- \frac{1}{d-4}\left(\gamma_i^{(1)}+\gamma_i^{(L)}\right)
  \right] \,. 
\end{align}
The expressions for $\gamma_i^{(2)}$, $\gamma_i^{(1)}$ and $\gamma_i^{(L)}$ can be found in Tab. 2 of \cite{Bijnens:1999hw} with the $l_i^r$ replaced by $l_i^q$. The $\gamma_i^{(2)}$ and $\gamma_i^{(1)}$ are pure numbers, $\gamma_i^{(L)}$ is linearly dependent on the $l_i^q$.

The renormalization at order $p^8$ goes similarly.  The subtractions happen via
\begin{align}
  \label{eq:p8renorm}  
  \tilde c_i = \frac{1}{F^2}\pi_{16}^3 (c\mu)^{3(d-4)}\Bigg[&\tilde c_i^q-\frac{\tilde\gamma_i^{(3)}}{(d-4)^3}- \frac{1}{(d-4)^2}\left(\tilde\gamma_i^{(2)}+\tilde\gamma_i^{(2L)}\right)
  \nonumber\\&
  - \frac{1}{d-4}\left(\tilde\gamma_i^{(1)}+\tilde\gamma_i^{(1L)}+\tilde\gamma_i^{(LL)}+\tilde\gamma_i^{(C)}\right)
  \Bigg] \,. 
  \end{align}
The   $\tilde\gamma_i^{(3)},\tilde\gamma_i^{(2)}$ and $\tilde\gamma_i^{(1)}$ are pure numbers.  The $\tilde\gamma_i^{(LL)}$ are quadratic in the $l_i^q$ . The $\tilde\gamma_i^{(1L)}$ and $\tilde\gamma_i^{(2L)}$ are linear in the $l_i^q$, $\tilde\gamma_i^{(LL)}$ is quadratic in the $l_i^q$ and $\tilde\gamma_i^{C}$ is linear in the $c_i^q$.
The needed coefficients are however not known in general. A number of combinations has shown up in the calulations performed here and earlier \cite{Lellouch:2025rnz,Bijnens:2017wba}. The combinations, called  $\tilde r_i$, can be rewritten in a similar fashion to \cref{eq:p8renorm}. 
 These are given in \cref{tab:gammai}.
\begin{table}
  \begin{center}
    \begin{tabular}{ccccc}
    \hline\hline
    $\tilde r_i$ & $\gamma_i^{(3)}$ &   $\gamma_i^{(2)}$  &  $\gamma_i^{(2L)}$ & $\gamma_i^{(1)}$\\
    \hline
    $\tilde r_{V0}$        & 0       &$-184/9$&$-16 l_6^q+32 l_5^q-16 l_2^q+32 l_1^q $                      &$-208/27    $ \\
    $\tilde r_{V1}$        & 0       &$128/81$&$(16/3) l_2^q-(32/3) l_1^q $                                 &$1013/972   $ \\
    $\tilde r_{V2}$        & $-8/81$ &$-8/243$&$(8/9) l_6^q-(4/9) l_2^q+(8/9) l_1^q $                       &$-169/5832  $ \\
    $\tilde r_{S0}$        & $-108$  &$-94   $&$- 72 l_3^q - 288 l_2^q - 504 l_1^q $                        &$-143/8     $ \\
    $\tilde r_{S1}$        & 60      &$40/3  $&$+ 18 l_4^q - 48 l_3^q + 96 l_2^q + 168 l_1^q $              &$-349/144   $ \\
    $\tilde r_{S2}$        & $-122/9$&$2/27  $&$- 12 l_4^q - 14 l_2^q - 22 l_1^q  $                         &$1103/1296  $ \\
    $\tilde r^\prime_{S0}$ & 0       & 0      &$2 l_7^q         $                                           &$0          $ \\
    $\tilde r^\prime_{S1}$ & 0       & 0      &$0                                            $              &$0          $ \\
    $\tilde r^\prime_{S2}$ & 0       & 0      &$0                                                          $&$0          $ \\
    $\tilde r_{F}$         & $-125/9$&$71/6  $&$- 14 l_4^q + (526/9) l_3^q - (28/3) l_2^q + (196/3) l_1^q  $&$-28223/6480$ \\
    $\tilde r_{M}$         &$185/9$  &$-2117/108 $&$(659/18) l_4^q - 8 l_3^q - (2/3) l_2^q - (136/3) l_1^q $&$-20183/6480$ \\
    \hline\hline
    \end{tabular}\\[4mm]
    \begin{tabular}{cccc}
    \hline  
    \hline
    $\tilde r_i$    &   $\gamma_i^{(1L)}$  &  $\gamma_i^{(LL)}$\\
    \hline
    $\tilde r_{V0}$ &$-(16/3) l_2^q-(8/3) l_1^q                     $&$-32 l_3^q l_6^q+64 l_3^q l_5^q                                           $\\
    $\tilde r_{V1}$ &$0                                             $&$8 (l_6^q)^2                                                          $\\
    $\tilde r_{V2}$ &$0                                             $&$-(4/3) (l_6^q)^2                                                       $\\
    $\tilde r_{S0}$ &$ - 36 l_2^q - 18 l_1^q                        $&$- 72 (l_3^q)^2                                                       $\\
    $\tilde r_{S1}$ &$ + 8 l_2^q + 4 l_1^q                          $&$ - 24 l_3^q l_4^q                                                    $\\
    $\tilde r_{S2}$ &$- (2/3) l_2^q - (1/3) l_1^q                   $&$- 3 (l_4^q)^2                                                        $\\
    $\tilde r^\prime_{S0}$ &$0$&$4l_3^q l_7^q$\\
    $\tilde r^\prime_{S1}$ &$0$&$0$\\
    $\tilde r^\prime_{S2}$ &$0$&$0$\\
    $\tilde r_{F}$  &$-(604/27) l_3^q- (433/30) l_2^q - (3/10) l_1^q$&$28 l_3^q l_4^q -32 (l_3^q)^2+(32/3) l_2^q l_3^q+(16/3) l_1^q l_3^q                  $\\
    $\tilde r_{M}$  &$(13/54) l_4^q+(53/6) l_3^q- (27/20) l_2^q$    &$7 (l_4^q)^2-6 l_3^q l_4^q+(56/3) l_2^q l_4^q+32 l_2^q l_3^q$\\
                    &$ - (122/15) l_1^q$                            &$+(88/3) l_1^q l_4^q+56 l_1^q l_3^q$\\
    \hline\hline
    \end{tabular}\\[4mm]
  \begin{tabular}{cc}
    \hline\hline
    $\tilde r_i$    &   $\gamma_i^{(C)}$\\
    \hline            
    $\tilde r_{V0}$ &$ -64c_{50}^q+256c_{47}^q-128c_{46}^q+64c_{44}^q-64c_{35}^q+224c_{34}^q+16c_{33}^q-24c_{32}^q-24c_{31}^q+32c_{30}^q$\\
      & $-96c_{29}^q-384c_{6}^q$\\
    $\tilde r_{V1}$ &$ (256/3)c_{53}^q-64c_{51}^q-64c_{50}^q+(32/3)c_{35}^q+(128/3)c_{6}^q$\\
    $\tilde r_{V2}$ &$ -(32/3)c_{53}^q+(32/3)c_{51}^q $\\
    $\tilde r_{S0}$ &$ - 2304c_{18}^q - 1152c_{17}^q - 3456c_{11}^q - 1728c_{10}^q + 576c_{9}^q + 1152c_{8}^q + 576c_{7}^q + 1152c_{6}^q   $\\
    $\tilde r_{S1}$ &$ - 192c_{23}^q - 96c_{22}^q - 96c_{20}^q - 96c_{9}^q - 192c_{8}^q - 96c_{7}^q - 288c_{6}
    ^q$\\
    $\tilde r_{S2}$ &$ 48c_{6}^q   $\\
    $\tilde r^\prime_{S0}$ &$ - 128c_{19}^q - 64c_{18}^q - 96c_{17}^q - 160c_{11}^q - 240c_{10}^q - 16c_{9}^q + 48c_{7}^q   $\\
    $\tilde r^\prime_{S1}$ &$ - 16c_{22}^q$\\
    $\tilde r^\prime_{S2}$ &$ 0   $\\
    $\tilde r_{F}$  &$ -832c_{18}^q-416c_{17}^q-64c_{16}^q+192c_{14}^q+16c_{13}^q-96c_{12}^q-768c_{11}^q-384c_{10}^q+160c_{9}^q$\\
       &$+320c_{8}^q+160c_{7}^q+192c_{6}^q-16c_{5}^q-112c_{4}^q+32c_{3}^q+64c_{2}^q-192c_{1}^q $\\                                
    $\tilde r_{M}$  & $ -32c_{20}^q-128c_{18}^q-64c_{17}^q+16c_{16}^q-48c_{14}^q-4c_{13}^q+24c_{12}^q-192c_{11}^q-96c_{10}^q-16c_{9}^q$\\
      & $-32c_{8}^q-16c_{7}^q+96c_{6}^q+8c_{5}^q+56c_{4}^q-8c_{3}^q-16c_{2}^q+48c_{1}^q    $\\
      \hline\hline                      
    \end{tabular}

  \end{center}
  \caption{The known coefficients of renormalization or subtraction constants at order $p^8$. $\tilde r_F$ and $\tilde r_M$ are from \cite{Bijnens:2017wba}. The $\tilde r_{Vi}$ are from \cite{Lellouch:2025rnz} and confirmed in this work. The $\tilde r_{Si}$ and $\tilde r^\prime_{Si}$ are new.}
  \label{tab:gammai}
\end{table}

%%%%%%%%%%%%%%%%%%%%%%%%%%%%%%%%%%%%%%%%%%%%%%%%%%%%%%%%%%%%%%%%%%%%%%%%%%%%%%%%%%%%%%%%%%%%%%%%%%%%%%%%%
\subsection{Weinberg Consistency Conditions and Renormalization Group}
\label{sec:mudependence}

The constants $l_i^q,h_i^q,c_i^q,\tilde c_i^q$ appearing in \cref{eq:p4renorm,eq:p6renorm,eq:p8renorm} are defined in $d=4-2\epsilon$ dimensions. In principle they should thus be expanded in $\epsilon$
\begin{align}
\label{eq:expandli}    
l_i^q = l_i^{q0}+\epsilon l_i^{q1}+\epsilon^2 l_i^{q2}+\cdots
\end{align}
and similarly for all the others. We now perform our calculations in terms of the $d$-dimensional versions.
Since the calculation at the end is fully finite we see that the $l_i^{qj}$ for $j\ge 1$ never contribute to any physical observables and can thus be safely neglected in the final results. In our final results for simplicity we use $l_i^q$ as notation rather than $l_i^{q0}$.

\newcommand{\mudmu}{\mu\frac{d}{d\mu}}
The coefficients in the bare Lagrangian $l_i,h_i,c_i,\tilde c_i$ are by definition $\mu$-independent. This allows to derive the $\mu$-dependence of the renormalized couplings as well as some relations between the various subtraction constants. The various subtraction coefficients can be $\mu$-dependent through their dependence on the LECs.

Let us first use $\mu d l_i/d\mu=0$ using \cref{eq:p4renorm} we then obtain
\begin{align}
-2\epsilon l_i^q+\gamma_i+\mudmu l_i^q=0.
\end{align}
In this we now insert \cref{eq:expandli} for the $l_i^q$ and we generate
\begin{subequations}
\begin{align}
\label{eq:runlia}
\mathcal{O}(1):& &\gamma_i+\mudmu l_i^{q0} &= 0\,,
\\
\label{eq:runlib}
\mathcal{O}(\epsilon^j):& &-2 l_i^{q(j-1)} + \mudmu l_i^{qj} &= 0\,. 
\end{align}
\end{subequations}
The first equation was derived in \cite{Gasser:1983yg}. The second concerns all the higher order in $\epsilon$ parts.

At order $p^6$ we use $\mu d c_i/d\mu=0$ leading to
\begin{align}
-4\epsilon c_i^q+\frac{\gamma_i^{(2)}}{\epsilon}-2\left(\gamma_i^{(2)}+\gamma_i^{(L)}\right)
  +\mudmu c_i^q+\frac{1}{2\epsilon}\mudmu\gamma_i^{(L)}=0\,.    
\end{align}
We now insert \cref{eq:expandli} for the $c_i^q$ and use \cref{eq:runlia,eq:runlib} to obtain
\begin{subequations}
\begin{align}
\label{eq:runcia}
\mathcal{O}(1/\epsilon):& & \gamma_i^{(2)}+\frac{1}{2}\left.\gamma_i^{(L)}\right|_{l_m^q\to -\gamma_m}&=0\,,
\\
\label{eq:runcib}
\mathcal{O}(1):& &  -2\gamma_i^{(1)}
  -\left.\gamma_i^{(L)}\right|_{l_m^q\to l_m^{q0}}+\mudmu c_i^{q0} &=0\,,
\\
\label{eq:runcic}
\mathcal{O}(\epsilon^j):& & 
-4 c_i^{q(j-1)} -\left.\gamma_i^{(L)}\right|_{l_m^q\to l_m^{qj}}+\mudmu c_i^{qj} &=0\,,
\end{align}
\end{subequations}
\Cref{eq:runcia} relates the leading divergence to the one obtained from one-loop diagrams only. The leading divergence is related to the leading logarithm as discussed at this order in \cite{Weinberg:1978kz}. In our later work \cite{Bijnens:1999hw,Bijnens:1997vq} we called them Weinberg consistency conditions and they were used as a check on the obtained divergences at two-loop order. \Cref{eq:runcib} gives the running of the $p^6$ LECs and can be found in \cite{Bijnens:1999hw}. \Cref{eq:runcic} gives the running of the higher order in $\epsilon$ parts.

At $p^8$ we use $\mudmu \tilde c_i=0$ to obtain
\begin{align}
-6\epsilon \tilde c_i^q-\frac{3}{4\epsilon^2}\tilde\gamma_i^{(3)}
 +\frac{3}{2\epsilon}\left(\tilde\gamma_i^{(2)}+\tilde\gamma_i^{(2L)} \right)    
 -3\left(\tilde\gamma_i^{(1)}+\tilde\gamma_i^{(1L)}+\tilde\gamma_i^{(LL)}+\tilde\gamma_i^{(C)} \right)    
\nonumber\\
+\mudmu \tilde c_i^q
-\frac{1}{4\epsilon^2}\mudmu\tilde\gamma_i^{(2L)}
+\frac{1}{2\epsilon}\left(\mudmu\tilde\gamma_i^{(1L)}+\mudmu\tilde\gamma_i^{(LL)}+\mudmu\tilde\gamma_i^{(C)}\right) &=0\,.
\end{align} 
We again insert the expansions of the LECs in $\epsilon$ and use the earlier equations of the $\mu$-dependence of the lower level LECs and obtain:
\begin{subequations}
\begin{align}
\label{eq:runria}
\mathcal{O}(1/\epsilon^2):& & \tilde\gamma_i^{(3)}+\frac{1}{3}\left.\tilde\gamma_i^{(2L)}\right|_{l_i^q\to -\gamma_i}&=0\,,
\\
\label{eq:runrib}
\mathcal{O}(1/\epsilon):& & \tilde\gamma_i^{(2)}+\frac{1}{3}\left.\tilde\gamma_i^{(L)}\right|_{l_i^q\to -\gamma_i}+\frac{1}{3}\left.\tilde\gamma_i^{(C)}\right|_{c_i^q\to 2\gamma_i^{(1)}}&=0\,,
\\
\label{eq:runric}
\mathcal{O}(1/\epsilon):& & \left.\tilde\gamma_i^{(2L)}\right|_{l_m^q\to l_m^{q0}}
+\frac{1}{2}\left.\tilde\gamma_i^{(LL)}\right|_{l_i^q l_k^q\to (-\gamma_i l_k^{q0}-\gamma_k l_i^{q0})}
+\frac{1}{2}\left.\tilde\gamma_i^{(C)}\right|_{c_i^q\to\left( \left.\gamma_i^{(L)}\right|_{l_i^q\to l_i^{q0}}\right)}&=0\,,
\\
\label{eq:runrid}
\mathcal{O}(1):& & -3\tilde\gamma_i^{(1)}-2\left.\tilde \gamma_i^{(1L)}\right|_{l_m^q\to -l_m^{q0}}
  -\left.\tilde \gamma_i^{(LL)}\right|_{l_m^q\to l_m^{q0}}-\left.\tilde \gamma_i^{(C)}\right|_{c_m^q\to c_m^{q0}}+\mudmu c_i^{q0}&=0\,.
\end{align}    
\end{subequations}
We have split the $\mathcal{O}(1/\epsilon)$ part in the one without and with $l_i^{q0}$. Note that to derive \cref{eq:runrid} we need to use \cref{eq:runric} with all $l_m^{q0}$ replace by $l_m^{q1}$. Since that equation is valid for all values of $l_m^{q0}$ it is also valid after this substitution. All occurrences of the $l_m^{q1}$ cancel in \cref{eq:runrid}.

We have now three sets of Weinberg consistency relations, \cref{eq:runria,eq:runrib,eq:runric}.
The coefficients shown in \cref{tab:gammai} satisfy them.  Neglecting the higher order in $\epsilon$ parts of the LECs is consistent with the running with  $\mu$ as can be seen from \cref{eq:runlia,eq:runcib,eq:runrid}.

In our final results, the $\mu$-dependence is in the LECs and $L_\pi=\log{M_\pi/\mu^2}$. The final results should be $\mu$-independent which can be checked using \cref{eq:runlia,eq:runcib,eq:runrid}.

We can also use \cref{eq:runric} to rewrite \cref{eq:runria} and obtain again the leading divergence from only one-loop diagrams, similar to the leading divergence at order $p^6$. These consistency relations haven been extensively used before to obtain higher order results, see e.g. \cite{Buchler:2003vw,Kivel:2008mf,Bijnens:2009zi,Bijnens:2010xg,Bijnens:2012hf,Bijnens:2013yca} and references therein.

%%%%%%%%%%%%%%%%%%%%%%%%%%%%%%%%%%%%%%%%%%%%%%%%%%%%%%%%%%%%%%%%%%%%%%%%%%%%%%%%%%%%%%%%%%%%%%%%%%%%%%%%%
\subsection{The $I=0$ vector current}
\label{sec:vectorsinglet}

We work in the equal mass case so the expressions for the vector current two-point function are valid for the three components of the $I=1$ vector current. The photon also has an $I=0$ part so we also present results for that part. However, Lagrangians are not fully worked out for this. We do not do that here but show that for the terms that can appear at the various orders there are enough terms such that all coefficients are independent. The couplings of the $I=0$ vector current via covariant derivatives of the meson fields of the $I=0$ vector current always vanish since the commutator with a singlet vector vanishes.

At order $p^4$ there is only one more term possible
\begin{align}
 \lag^{I=0}_4 = h_4\left(\trace{F_{L\mu\nu}}\trace{F_L^{\mu\nu}}+\trace{F_{R\mu\nu}}\trace{F_R^{\mu\nu}}\right)\,.
\end{align}
At order $p^6$ the vector two-point function can have constant terms and a linear in $t$ term as well as terms that include interactions with mesons; some examples are
\begin{align}
\lag^{I=0}_6 &=
 c_{58}\left( \trace{D_\rho F_{L\mu\nu}}\trace{D^\rho F_L^{\mu\nu}}+\trace{D_\rho  F_{R\mu\nu}}\trace{D^\rho F_R^{\mu\nu}} \right)
 \nonumber\\&
+ c_{59} \trace{\chi_+}\left(  \trace{F_{L\mu\nu}}\trace{F_L^{\mu\nu}}
                 +\trace{F_{R\mu\nu}}\trace{F_R^{\mu\nu}}\right)
\nonumber\\&
+c_{60}\trace{u_\mu u^\mu}\left(  \trace{F_{L\mu\nu}}\trace{F_L^{\mu\nu}}+\trace{F_{R\mu\nu}}\trace{F_R^{\mu\nu}}\right)+\cdots\,.
\end{align}

Because of isospin the singlet vector current does not couple to two pions. So, to order $p^8$ there are only diagrams involving tadpoles. The vector two-point functions can now have terms up to $t^2$. Examples of terms that generate these are
\begin{align}
 \lag^{I=0}_8 &=
\tilde c_{476}\left( \trace{D^2 F_{L\mu\nu}}\trace{D^2 F_L^{\mu\nu}}+\trace{D^2  F_{R\mu\nu}}\trace{D^2 F_R^{\mu\nu}} \right)
\nonumber\\&
+\tilde c_{477} \trace{\chi_+}\left(  \trace{D_\rho F_{L\mu\nu}}\trace{D^\rho F_L^{\mu\nu}}
                 +\trace{D_\rho F_{R\mu\nu}}\trace{D^\rho F_R^{\mu\nu}}\right)
\nonumber\\&
+\tilde c_{478}\trace{\chi\chi^\dagger}\left(  \trace{F_{L\mu\nu}}\trace{F_L^{\mu\nu}}+\trace{F_{R\mu\nu}}\trace{F_R^{\mu\nu}}\right)+\cdots\,.
\end{align}

The singlet vector current couples to 3 pions via the Wess-Zumino-Witten term but this contributes first to order $p^{10}$ to the vector two-point function.

A full analysis obtaining all relevant Lagrangian terms has not been performed. The examples above are just to show that all different possible terms can occur.

%%%%%%%%%%%%%%%%%%%%%%%%%%%%%%%%%%%%%%%%%%%%%%%%%%%%%%%%%%%%%%%%%%%%%%%%%%%%%%%%%%%%%%%%%%%%%%%%%%%%%%%%%%%%
\section{Integrals}
\label{sec:integrals}

This section contains nothing new. Most of it is well-known and the irreducible three-loop integrals
needed are taken from the work of \cite{Lellouch:2025rnz,Lellouch:2026xdr}. The reduction to master integrals using IBP relations has been done using Kira 3.1 \cite{Maierhofer:2017gsa,Lange:2025fba}. The standard choice of master integrals does not coincide with the one of \cite{Lellouch:2025rnz} but we have enforced the same choice of master integrals.

Loop momenta are designated by $p_1,p_2,p_3$, the external momentum is designated by $q$ and we use $t= q^2/M^2$ at the integral level. The dimension is $d=4-2\epsilon$. 

At one loop the integrals we use are defined by
\begin{align}
I_{\nu_1\nu_2}(t) &= \dfrac{1}{\pi_{16} C(\epsilon,M)}M^{2\nu_1+2\nu_2-4}
\int \dfrac{d^d p}{i(2\pi)^d}\dfrac{1}{\left(p^2-M^2+i\varepsilon\right)^{\nu_1}\left(\left(p-q\right)^2-M^2+i\varepsilon\right)^{\nu_2}}\,.
\end{align} 
where we used the notation
\begin{align}
\pi_{16} &= \dfrac{1}{16\pi^2},& C(\epsilon,M) &= e^{-\epsilon\left(\gamma_E-\log(4\pi)\right)}M^{-2\epsilon}\,.
\end{align}
This way the integrals $I_{\nu_1\nu_2}$ are dimensionless and only depend on $t$, they are also real below threshold. The prefactors in the two- and three-loop integrals are chosen to have the same effect.

We only need two of these integrals and their expressions to the order we need are given by
\begin{align}
I_{10} &= \dfrac{1}{\epsilon}\left(1+\epsilon+\epsilon^2+\epsilon^3\right)\left(1+\epsilon^2\dfrac{\zeta_2}{2}-\epsilon^3\dfrac{\zeta_3}{3}\right) \,,
\nonumber\\
I_{11} &=  \dfrac{1}{\epsilon}\left(1+\epsilon^2\dfrac{\zeta_2}{2}-\epsilon^3\dfrac{\zeta_3}{3}\right)
  \left(1-\epsilon J_q^{(1)}(t)+\epsilon^2 J_q^{(2)}(t)- \epsilon^3 J_q^{(3)}(t)\right)\,.
\end{align}
The $\zeta_n$ are the values of the Riemann $\zeta$ function at $n$.
The needed $J_q^{(n)}(t)$ are known analytically, see e.g. App. C.1 in \cite{Lellouch:2025rnz} and can be calculated
numerically also easily from
\begin{align}
  J_q(n,t) &= \int_0^1 dx\,\log^n\left(1-x(1-x)t\right)\,.
\end{align}

To two loop order we can in principle have five different propagators
\begin{align}
 k_1&= p_1\,,& k_2&= p_2\,,&k_3 &= p_1-q\,,& k_4&=p_2-q\,,&k_5&=p_1+p_2\,. 
\end{align}
With $\nu=\sum_{1,5}\nu_i$ we define the two-loop integrals as
\begin{align}
I_{\nu_1\nu_2\nu_3\nu_4\nu_5}(t) &= \dfrac{1}{\pi_{16}^2 C(\epsilon,M)^2}M^{2\nu-8}
\int \dfrac{d^d p_1}{i(2\pi)^d}\dfrac{d^d p_2}{i(2\pi)^d}
\prod_{i=1,5}\dfrac{1}{\left(k_i^2-M^2+i\varepsilon\right)^{\nu_i}}\,.
\end{align} 
Using the IBP relations everthing needed can be reduced to
\begin{align}
  I_{11000}&=I_{10}^2,&I_{11100}&=I_{10}I_{11},&\qquad&\text{and}\qquad& I_{11110}&=I_{11}^2\,.
\end{align}
These are all factorizable and can be expressed in terms of the one-loop integrals as shown.

To three loop order we can have 9 different propagators and we choose
\begin{align}
 k_1&= p_1\,,& k_2&= p_2\,,&k_3 &= p_3,& k_4&=p_1-q\,,& k_5&=p_2-q\,,&k_6&=p_3-q\,,
 \nonumber\\
 k_7&=p_1+p_3\,,&k_8&=p_2+p_3\,,&k_9&=p_1+p_2\,. 
\end{align}
Using $\nu=\sum_{i=1,9}$ the definition of the three-loop integrals is
\begin{align}
I_{\nu_1\ldots\nu_9}(t) &= \dfrac{1}{\pi_{16}^3 C(\epsilon,M)^3}M^{2\nu-12}
\int \dfrac{d^d p_1}{i(2\pi)^d}\dfrac{d^d p_2}{i(2\pi)^d}
\prod_{i=1,5}\dfrac{1}{\left(k_i^2-M^2+i\varepsilon\right)^{\nu_i}}\,.
\end{align} 
The IBP reduction leads to 11 master integrals which we choose to be the same as in \cite{Lellouch:2025rnz}.
Four of them are factorizable in lower-loop integrals and these are
\begin{align}
  I_{111\,000\,000} &= I_{10}^3\,,&I_{111\,100\,000}&= I_{10}^2 I_{11}\,,&I_{111\,110\,000}&= I_{10} I_{11}^2\,,&I_{111\,111\,000}&=  I_{11}^3\,.
\end{align}
The remaining 7 master integrals are
\begin{align}
 I_{110\,000\,110}&\equiv E_0(d)\,,&I_{100\,010\,110} &\equiv E_1(d,t)\,,&
 I_{200\,010\,110} &\equiv E_2(d,t)\,,
 \nonumber\\
 I_{300\,010\,110} &\equiv E_3(d,t)\,, &I_{110\,100\,110} &\equiv E_4(d,t)\,, &I_{110\,110\,110} &\equiv E_5(d,t)\,,
 \nonumber\\
 I_{210\,110\,110} &\equiv E_6(d,2)\,.
\end{align}
These are all integrals of elliptic type and generalizations and the hardest part of \cite{Lellouch:2025rnz,Lellouch:2026xdr} was in fact their evaluation.  In this work we have used their results. The divergent parts are known analytically and the finite parts are treated differently for the different cases. For $E_0(4-2\epsilon)$ it is known exactly. For $E_{1,2,3}$ the finite, or $\epsilon^0$, part can be expressed in terms of the finite part in two dimensions called $\overline E_{1,2,3}(2,t)$. The needed parts of $E_4$ can be expressed in terms of $\overline E_{1,2,3}(2,t)$ as well. Finally the finite parts of $E_{5,6}$ are expressed in terms of $\overline E_{5,6}(4,t)$.

The expressions for the differential equations and the dimensional shifting relations in App. B and C and the values at $t=0$ of \cite{Lellouch:2025rnz} we have checked as well. The Schouten relations used and the actual expressions of the integrals we have taken over from them. The results for the main vector two-point function fully agree and the scalar two-point functions can be expressed properly as well, providing a consistency check on the results of \cite{Lellouch:2025rnz,Lellouch:2026xdr}\,.

%%%%%%%%%%%%%%%%%%%%%%%%%%%%%%%%%%%%%%%%%%%%%%%%%%%%%%%%%%%%%%%%%%%%%%%%%%%%%%%%%%%%%%%%%%%%%%%%%%%%%%%%%%%%%%%%%%
\section{Results}
\label{sec:results}

In the remainder of this paper we have rewritten the pion mass and decay constants which are $M^2=2B \hat m$ and $F$
in terms of their physical values $M_\pi^2$ and $F_\pi$. The first correction can be found in \cite{Gasser:1983yg},
the second one in \cite{Bijnens:1997vq,Burgi:1996qi,Bijnens:1995yn}. The third order is known \cite{Bijnens:2017wba} but is not needed here. So from now on
\begin{align}
t &\equiv\dfrac{q^2}{M_\pi^2}\,,&L_\pi&=\log\dfrac{M_\pi^2}{\mu^2}\,.  
\end{align}

The calculation can be done in the usual fashion, deriving the Feynman rules from the Lagrangians in \cref{sec:lagrangians} and then working through the usual ChPT power counting. The lowest possible order, tree-level diagrams with vertices from $\lag_2$ or $\order{p^2}$ vanishes for all processes considered here.

\begin{figure}
\begin{center}
  \includegraphics[width=0.5\textwidth]{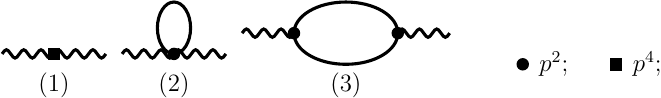}
\end{center}
\caption{The diagrams at \order{p^4}. The symbols for the vertices are indicated to the right.}
\label{fig:p4}
\end{figure}

We expand the functions $\Pi_V$ and $\Pi_S$ as
\begin{align}
 \Pi_V(q^2) &= \pi_{16} \Pi_V^{(4)}(t) +  \pi_{16}^2\dfrac{M_\pi^2}{F_\pi^2} \Pi_V^{(6)}(t)+  \pi_{16}^3\dfrac{M_\pi^4}{F_\pi^4} \Pi_V^{(8)}(t)+\cdots\,,
\nonumber\\
 \Pi_S(q^2) &= 4B^2\pi_{16} \Pi_S^{(4)}(t) + 4B^2 \pi_{16}^2\dfrac{M_\pi^2}{F_\pi^2} \Pi_S^{(6)}(t)+4 B^2  \pi_{16}^3\dfrac{M_\pi^4}{F_\pi^4} \Pi_S^{(8)}(t)+\cdots\,.
\end{align} 
At $\order{p^4}$ there are three diagrams shown in \cref{fig:p4}.
The two-point functions considered here were calculated in \cite{Gasser:1983yg} to this order and our results agree with theirs and with \cite{Lellouch:2025rnz} for $\Pi_V^{(4)I=1}$.
\begin{subequations}
\begin{align}
\label{eq:resultsp4}  
\Pi_V^{(4)I=1} &= 2\left[\dfrac{4-t}{3t}J_q^{(1)}(t)-\dfrac{1+3L_\pi}{9}\right]+16 h_2^q\,,
\\
\Pi_V^{(4)I=0} &= 32 h_2^q+64 h_4^q\,,
\\
\Pi_S^{(4)I=1} &= h_3^q\,,
\\
\Pi_S^{(4)I=0} &= -\dfrac{3}{2}J_q^{(1)}(t)-\dfrac{3}{2}-\dfrac{3}{2}L_\pi+2 l_3^q+2h_1^q\,.
\end{align}
\end{subequations}
$\Pi_V^{(4)I=0}$ and
$\Pi_S^{(4)I=1}$ are pure LEC contributions, no loops contribute at this order.

\begin{figure}
\begin{center}
  \includegraphics[width=0.8\textwidth]{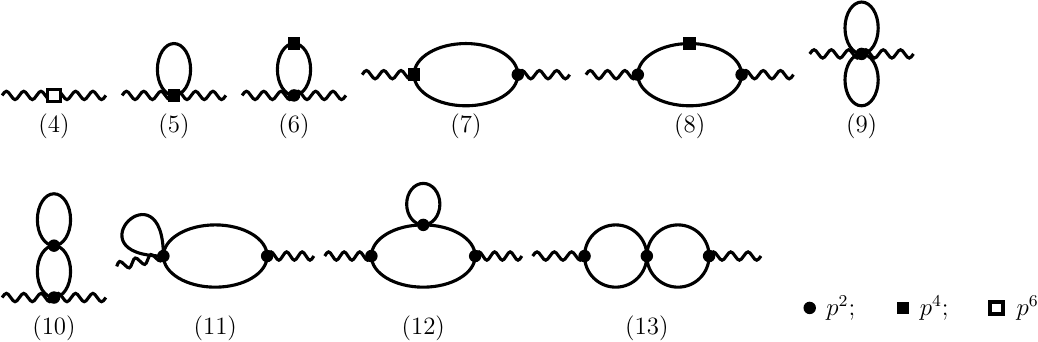}
\end{center}
\caption{The diagrams at \order{p^6}. The symbols for the vertices are indicated to the bottom right.}
\label{fig:p6}
\end{figure}

The diagrams at the next order, \order{p^6}, are shown in \cref{fig:p6}.
The calculation at two-loop order in the case of three-flavour perturbation theory was done long ago \cite{Golowich:1995kd,Amoros:1999dp,Bijnens:2011xt}. The finite volume and partially quenched cases are in \cite{Bijnens:2017esv}. The scalar case at this order we calculated a long time ago but never published. The results obtained here are in agreement with all earlier results and are
\begin{subequations}
\begin{align}
\label{eq:resultsp6}  
\Pi_V^{(6)I=1} =&\,
       J_q^{(1)}(t)^2   \left(  - \dfrac{8}{9} + \dfrac{16}{9} \dfrac{1}{t} + \dfrac{1}{9} t \right)
        + L_\pi^2   \dfrac{t}{9}  
      + L_\pi   \left(  - 8 l_6^q + 16 l_5^q + \dfrac{2}{27} t + \dfrac{4}{3} t l_6^q \right)
\nonumber\\       
       &+ J_q^{(1)}(t)\left[ L_\pi   \left(  - \dfrac{8}{9} + \dfrac{2}{9} t \right)
        - \dfrac{8}{27} - \dfrac{16}{3} l_6^q + \dfrac{2}{27} t + \dfrac{4}{3} t l_6^q \right]
\nonumber\\&        
       - 32c_{34}^q + \dfrac{1}{81} t - 8 tc_{56}^q + \dfrac{4}{9} t l_6^q\,,
\\
\Pi_V^{(6)I=0} =&\,
   -64 c_{34}^q-16 c_{56}^q t + d_{60}^q+ d_{61}^q t\,,
\\
\Pi_S^{(6)I=1} = &\,
 L_\pi    l_7^q 
       + 32c_{11}^q + 48c_{10}^q - 4 tc_{57}^q + 2 tc_{54}^q + 8 tc_{22}^q \,,
\\
\Pi_S^{(6)I=0} = &\,
        J_q^{(1)}(t)^2   \left(  - \dfrac{3}{4} + \dfrac{3}{2} t \right)
       + L_\pi^2   \left(  - \dfrac{9}{4} + \dfrac{3}{2} t \right)
      + L_\pi   \left(  - 3 - 18 l_3^q + 3 t - 3 t l_4^q \right)
       \nonumber\\ &
       + J_q^{(1)}(t)   \left[ L_\pi   (  - 3 + 3 t ) - \dfrac{3}{2} - 12 l_3^q + 3 t - 3 t l_4^q \right]
        + 192c_{11}^q + 96c_{10}^q 
       \nonumber\\ &
       - 12 l_3^q - \dfrac{3}{4}+ \dfrac{3}{2} t + 8 tc_{57}^q + 4 t 
        c_{54}^q + 32 tc_{23}^q + 16 tc_{22}^q - 3 t l_4^q\,.
\end{align}
\end{subequations}
$\Pi_V^{(6)I=0}$ is again a pure LEC contribution, no loops contribute.  $\Pi_S^{(6)I=1}$ is still a polynomial in $t$ but has tadpole contribitions. $d_{60}^q$ and $d_{61}^q$ are combinations of the new LECs discussed in \cref{sec:vectorsinglet}.

\begin{figure}
\begin{center}
  \includegraphics[width=0.8\textwidth]{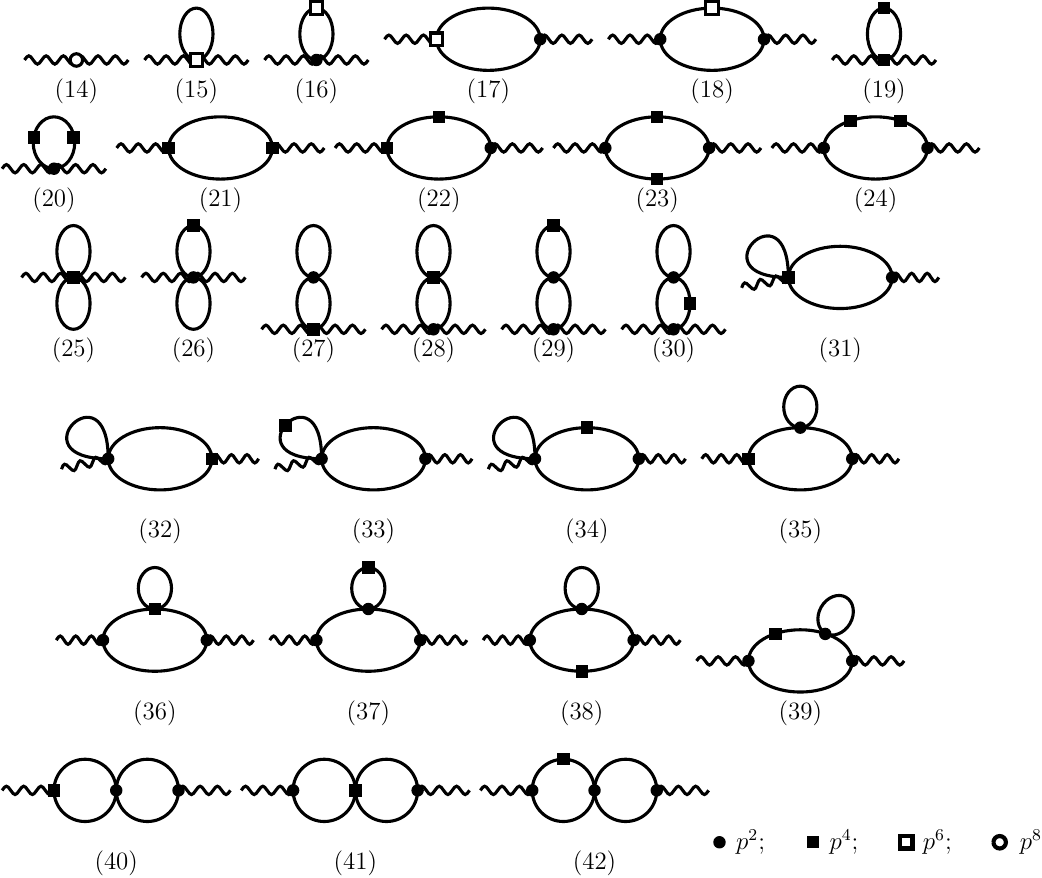}
\end{center}
\caption{The diagrams at \order{p^8} with less than three loops. The symbols for the vertices are indicated to the bottom right.}
\label{fig:p81}
\end{figure}

\begin{figure}
\begin{center}
  \includegraphics[width=0.8\textwidth]{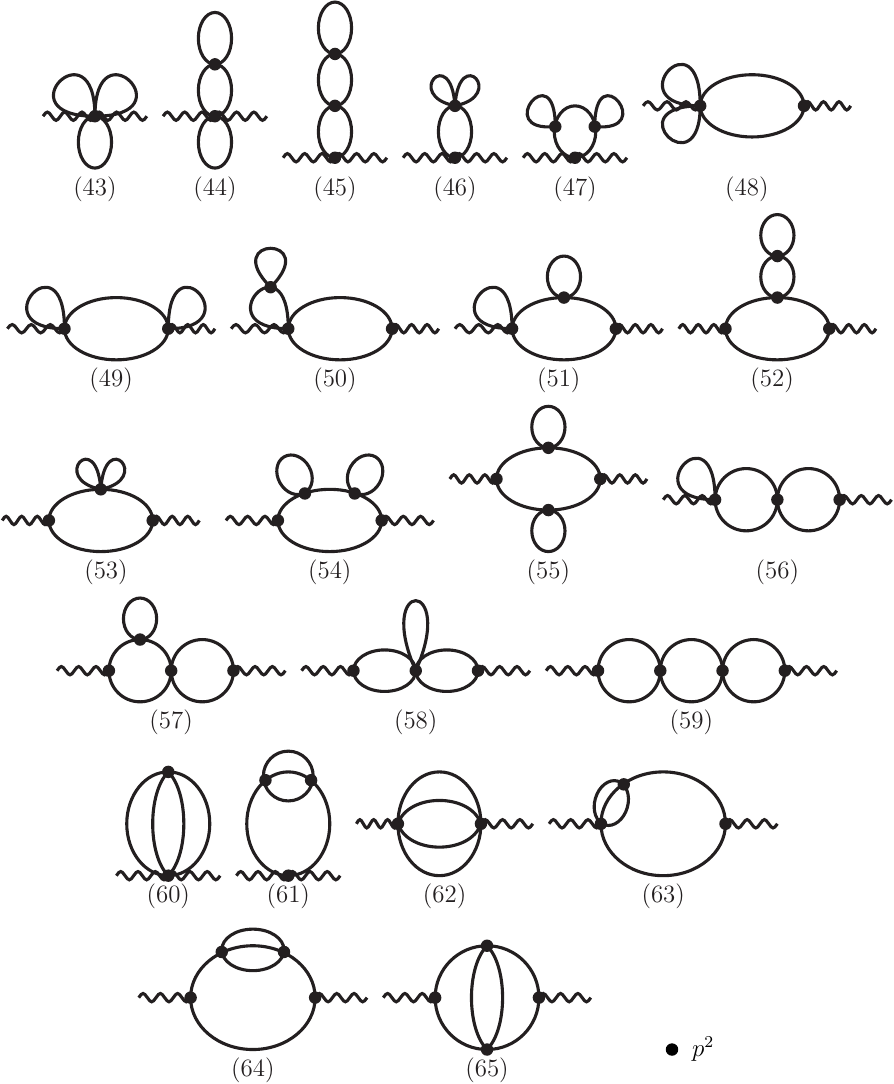}
\end{center}
\caption{The three-loop diagrams at \order{p^8}. The symbol for the vertices is indicated to the bottom right.}
\label{fig:p82}
\end{figure}

Going to the next order, \order{p^8}, there are many more diagrams. Those involving less than three loops are shown in \cref{fig:p81} and those involving three loops in \cref{fig:p82}. 
The last six diagrams are those that lead to genuine, non factorizable, three-loop integrals.

The simplest to express is the singlet vector current case. It is a polynomial in $t$ with terms up to order $t^2$,
there are contributions from tadpole diagrams as well, so there is now dependence on the pion mass via $L_\pi$. To get the full tadpole expressions the $p^6$ Lagrangian including the vector singlet is needed, which is not known yet. Given that, it makes no sense to show the partial expression.

The next one is the scalar $I=1$ two-point function. Again only tadpole diagrams contribute. The $p^4$ Lagrangian only has couplings to two $I=1$ scalar currents. This can be seen most easily in the sigma model parametrization used in \cite{Gasser:1983yg} and only the $l_7$ term can contribute. The diagrams with $p^4$ vertices could have in principle a scalar $I=1$ coupling to two-pions but the scalar enforces that pions must be in an even exchange state which cannot produce $I=1$. So again the $I=1$ scalar two-point function is a polynomial in $t$ up to order $t^2$,
with the contribution from the $p^8$ Lagrangian given by $\tilde r^{\prime q}_S$ as the appearing combinations.
The results is finite with the coefficients as given in \cref{tab:gammai}.
\begin{align}
  \Pi_S^{(8)I=1} =& t^2 \tilde r_{S2}^{\prime q} + t\left[\tilde r_{S1}^{\prime q}- 8 l_4^qc_{57}^q + 4 l_4^qc_{54}^q + 16 l_4^qc_{22}^q +L_\pi  ( 8c_{57}^q - 4c_{54}^q - 24c_{22}^q )
\right]
\nonumber\\
&+ L_\pi^2   (  - 3 l_7^q ) + L_\pi   ( 2 l_4^q l_7^q - 64c_{19}^q - 32c_{18}^q - 48c_{17}^q - 160c_{11}^q - 240c_{10}^q - 8 
        c_{9}^q + 24c_{7}^q)
\nonumber\\&
         + \tilde r^{\prime q}_{S0} + 64 l_4^qc_{11}^q + 96 l_4^qc_{10}^q - 64 l_3^qc_{11}^q - 96 l_3^qc_{10}^q      \,.
\end{align}

The other two are very long. They are split up according to
\begin{align}
  \Pi^{(8)}_{V} &= \Pi^E_{V} +\Pi^{J}_{V}+\Pi^{C}_{V}+\Pi^{L}_{V}+\Pi^{\zeta}_{V}+\tilde r^q_{V0}
  +\tilde r^q_{V1}t+\tilde r^q_{V2}t^2 \,.
\end{align}
and the same for $V\to S$. The $\tilde r_i^q$ are the contributions from the $p^8$ Lagrangian via diagram~(14) in \cref{fig:p81}.

The results are for the scalar $I=0$ case:
\begin{align}
  \label{eq:piSE}
\Pi^{E\,I=0}_S &=  
       \overline E_1(2,t)   \left( \dfrac{19699}{1296} - \dfrac{364}{27} \dfrac{1}{t} - \dfrac{1889}{432} t + \dfrac{1801}{1728} 
         t^2 - \dfrac{1129}{20736} t^3 \right)
\nonumber\\&
       + \overline E_2(2,t)   \left( \dfrac{19847}{108} - \dfrac{1456}{27} \dfrac{1}{t} - \dfrac{53405}{648} t + \dfrac{4421}{216} 
         t^2 - \dfrac{2035}{864} t^3 + \dfrac{1633}{20736} t^4 \right)
\nonumber\\&
       + \overline E_3(2,t)   \left( \dfrac{14420}{81} - \dfrac{32321}{324} t + \dfrac{11513}{432} t^2 - \dfrac{311}{81} t^3
          + \dfrac{1633}{10368} t^4 \right)
\nonumber\\&
       + \overline E_5(4,t)   \left( \dfrac{25}{4} - \dfrac{3}{2} t \right)
\nonumber\\&
       + \overline E_6(4,t)   \left(  - \dfrac{22}{3} t + \dfrac{25}{6} t^2 - \dfrac{7}{12} t^3 \right)\,,
\end{align}
\begin{align}
  \label{eq:piSJ}
\Pi_S^{J\,I=0} &=
       J_q^{(3)}(t)   ( \dfrac{25}{24} - \dfrac{29}{72} t + \dfrac{7}{144} t^2 )
       + J_q^{(2)}(t)   (  - \dfrac{25}{8} - \dfrac{37}{24} t + \dfrac{35}{48} t^2 )
\nonumber\\&
       + J_q^{(1)}(t) J_q^{(2)}(t)   \left( \dfrac{25}{4} - \dfrac{10}{3} t + \dfrac{7}{12} t^2 \right)
       + J_q^{(1)}(t)^3   \left(  - \dfrac{3}{8} + \dfrac{3}{2} t - \dfrac{3}{2} t^2 \right)
\nonumber\\&
       + J_q^{(1)}(t)^2   \left( \dfrac{1}{12} (31 + 98 L_\pi) t - \dfrac{1}{24} (93 + 122 L_\pi) 
         t^2 - \dfrac{1}{24} (113 + 155 L_\pi) \right)
\nonumber\\&
       + J_q^{(1)}(t)   \Bigg[  - \dfrac{3}{32} \left( - 296 L_\pi + 140 L_\pi^2 + (103 - 100 \zeta_2)\right)
\nonumber\\&\hspace*{1.7cm}\frac{1}{216} \left(1152 L_\pi + 2340 L_\pi^2 + (1654 - 783 \zeta_2)\right) t
\nonumber\\&\hspace*{1.7cm}
           - \dfrac{1}{432} 
         (4356 L_\pi + 2196 L_\pi^2 + (2339 - 189 \zeta_2)) t^2 \Bigg]\,,
\end{align}
\begin{align}
  \label{eq:piSC}
\Pi_S^{C\,I=0} &=
       J_q^{(1)}(t) \left(t^2   24c_{6}^q - 3 t r^q_{S2} - 3 r^q_{S1}\right)
       + t^2   \left( 24 L_\pi c_{6}^q + 24c_{6}^q\right)
\nonumber\\&         
       + t   \Big[3  r^q_{S2} - 16 l_4^qc_{57}^q + 8 l_4^qc_{54}^q + 64 l_4^qc_{23}^q + 32 l_4^qc_{22}^q
\nonumber\\& \hspace*{0.8cm}        
          +\left(3 r^q_{S2}+16 c_{57}^q + 8c_{54}^q + 160c_{23}^q + 80c_{22}^q
          + 48c_{6}^q\right) L_\pi \Big]
\nonumber\\&         
       - 6 (r^q_{S1} + 80c_{11}^q + 40_{10}^q ) L_\pi
       - 3 r^q_{S1}+ 384 c^2_{11} +192 l_4^q c_{10}^q - 384 l_3^qc_{11}^q - 192 l_3^qc_{10}^q\,.
\end{align}
This we have simplified using the combinations that show up in the pion scalar form, defined in \cite{Bijnens:1999hw,Bijnens:1998fm}:
\begin{align}
  r^q_{S1} &= 3 r^q_M = 3(-32 c_{6}^q-16 c_{7}^q-32 c_{8}^q-16 c_{9}^q+48 c_{10}^q+96 c_{11}^q
    +32 c_{17}^q+64 c_{18}^q)\,,
    \nonumber\\
  r^q_{S2} &=   32 c_{6}^q+16 c_{7}^q+32 c_{8}^q+16 c_{9}^q+16 c_{20}^q\,.
\end{align} 
\begin{align}
  \label{eq:piSL}
\Pi_S^{L\,I=0} &=  
       J_q^{(1)}(t)^2 \Bigg[ t^2    \dfrac{1}{2} \left(6 l_4^q + 7 l_2^q + 11 l_1^q\right)
       +  t    \dfrac{1}{2} \left(3 l_4^q + 24 l_3^q - 20 l_2^q - 40 l_1^q\right)
\nonumber\\&\hspace*{1.6cm}         
       - \dfrac{1}{2} \left(3 l_4^q - 3 l_3^q - 28 l_2^q - 44 l_1^q\right)\Bigg]
\nonumber\\&         
       + J_q^{(1)}(t) \Bigg\{ t^2   \dfrac{1}{6} \left[6 \left(6 l_4^q + 7 l_2^q + 11 l_1^q\right) L_\pi + 
         36 l_4^q - 9 (l_4^q)^2 + 38 l_2^q + 64 l_1^q\right]
\nonumber\\&\hspace*{1.6cm}         
       +  t   \dfrac{1}{3} \Big[6 \left(3 l_4^q + 12 l_3^q - 17 l_2^q - 31 l_1^q\right) L_\pi
\nonumber\\&\hspace*{2.5cm}         
        + 9 l_4^q - 18 (l_4^q)^2 + 72 l_3^q - 36 l_3^q l_4^q - 40 l_2^q - 110 l_1^q \Big ]
\nonumber\\&\hspace*{1.6cm}         
        - 3 \left[l_4^q - l_3^q + 8 l_3^q l_4^q - 2 l_2^q - 11 l_1^q
          + (2 l_4^q - 17 l_3^q - 24 l_2^q - 42 l_1^q) L_\pi\right]\Bigg\}
\nonumber\\&         
       + t^2   \dfrac{1}{18} \Big[9 (6 l_4^q + 7 l_2^q + 11 l_1^q) L_\pi^2 + 3 (36 
         l_4^q - 9 (l_4^q)^2 + 38 l_2^q + 64 l_1^q) L_\pi
\nonumber\\&\hspace*{1.6cm}         
         + (54 l_4^q - 27 (l_4^q)^2 + 55 l_2^q + 95 l_1^q) \Big]
\nonumber\\&         
         + t  \dfrac{1}{2}  \Big[
           3 (3 l_4^q + 8 l_3^q - 16 l_2^q - 28 l_1^q) L_\pi^2
          + 4 (3 l_4^q - 3 (l_4^q)^2 + 12 l_3^q - 6 l_3^q l_4^q - 13 l_2^q - 29 
         l_1^q) L_\pi
\nonumber\\&\hspace*{1.6cm}         
         +  3 (l_4^q - 4 (l_4^q)^2 + 8 l_3^q - 8 l_3^q l_4^q - 4 l_2^q - 12 l_1^q)
           \Big]
\nonumber\\&         
       - \dfrac{3}{2} \Big[3 (l_4^q - 15 l_3^q - 16 l_2^q - 28 l_1^q) L_\pi^2
         + 2 (2 l_4^q - 17 l_3^q + 12 l_3^q l_4^q - 12 l_2^q - 36 l_1^q) L_\pi
\nonumber\\&\hspace*{1.6cm}         
        + l_4^q - l_3^q + 16 l_3^q l_4^q - 2 l_2^q - 11 l_1^q \Big]\,,
\end{align}
\begin{align}
 \label{eq:piSzeta} 
\Pi_S^{\zeta\,I=0} &=
       - t^2    \dfrac{1}{15552} \left(59346 L_\pi + 78408 L_\pi^2 + 26352 L_\pi^3 + 7 (
         9667 - 1944 \zeta_2)\right) 
\nonumber\\&         
       + t    \dfrac{1}{3456} \left(( - 18516 L_\pi + 17280 L_\pi^2 + 15552 L_\pi^3 + 87895
          - 1728 \zeta_3 - 6912 \zeta_2\right) 
\nonumber\\&         
       - \dfrac{1}{1728} ( - 4860 L_\pi - 44712 L_\pi^2 + 13608 L_\pi^3 + (151313 - 3600 
      \zeta_3 + 5400 \zeta_2))\,.
\end{align}
\Cref{eq:piSE,eq:piSJ,eq:piSC,eq:piSL,eq:piSzeta} are the main new results of this paper.

%%%%%%%%%%%%%%%%%%%%%%%%%%%%%%%%%%%%%%%%%%%%%%%%%%%%%%%%%%%%%%%%%%%%%%%%%%%%%%%%%%%%%%%%%%%%
The results for the vector two-point function \cref{eq:defVtwopoint} are:
\begin{align}
\Pi^{E\,I=1}_V &=
       \overline E_1(2,t)   \left( \dfrac{17327}{1458} + \dfrac{1952}{81} \dfrac{1}{t^2} - \dfrac{20813}{486} \dfrac{1}{t} - \dfrac{47}{243} 
         t - \dfrac{233}{3888} t^2 + \dfrac{107}{46656} t^3 \right)
\nonumber\\&
       + \overline E_2(2,t)   \left( \dfrac{32126}{243} + \dfrac{7808}{81} \dfrac{1}{t^2} - \dfrac{72214}{243} \dfrac{1}{t}
        - \dfrac{32287}{2916} t - \dfrac{2209}{1944} t^2 + \dfrac{257}{1944} t^3 - \dfrac{143}{46656} t^4 \right)
\nonumber\\&
       + \overline E_3(2,t)   \left( \dfrac{99722}{729} - \dfrac{5216}{27} \dfrac{1}{t} - \dfrac{29413}{1458} t - \dfrac{316}{243} 
         t^2 + \dfrac{166}{729} t^3 - \dfrac{143}{23328} t^4 \right)
\nonumber\\&
       + \overline E_5(4,t)   \left( \dfrac{13}{9} + \dfrac{2}{3} \dfrac{1}{t} - \dfrac{1}{3} t \right)
\nonumber\\&
       + \overline E_6(4,t)   \left(  - \dfrac{100}{9} + \dfrac{143}{27} t - \dfrac{19}{27} t^2 + \dfrac{1}{54} t^3 \right)\,,
\end{align}
\begin{align}
\Pi_V^{J\,I=1} &=
        J_q^{(3)}(t)   \left( \dfrac{1}{108} + \dfrac{1}{9} \dfrac{1}{t} - \dfrac{1}{324} t - \dfrac{1}{648} t^2 \right)
       + J_q^{(2)}(t)   \left(  - \dfrac{151}{36} - \dfrac{1}{3} \dfrac{1}{t} + \dfrac{103}{108} t - \dfrac{5}{216} t^2 \right)
\nonumber\\&
       + J_q^{(1)}(t) J_q^{(2)}(t)   \left(  - \dfrac{4}{3} + \dfrac{2}{3} \dfrac{1}{t} + \dfrac{8}{27} t - \dfrac{1}{54} t^2 \right)
       + J_q^{(1)}(t)^3   \left(  - \dfrac{8}{9} + \dfrac{32}{27} \dfrac{1}{t} + \dfrac{2}{9} t - \dfrac{1}{54} t^2 \right)
\nonumber\\&
       + J_q^{(1)}(t)^2   \left(  - \dfrac{1}{27} (1 + L_\pi) t^2 - \dfrac{2}{27} (5 + 48 L_\pi) 
         \dfrac{1}{t} + \dfrac{1}{54} (63 + 4 L_\pi) t - \dfrac{1}{54} (275 - 64 L_\pi) \right)
\nonumber\\&
       + J_q^{(1)}(t)   \Bigg(
          \dfrac{1}{3888} (- 144 L_\pi^2 + (97 - 54 \zeta_2)) t^2 
        + \dfrac{1}{324} (1104 L_\pi + 576 L_\pi^2 + (1628 + 27 \zeta_2)) 
\nonumber\\&\hspace*{1.6cm}
         - \dfrac{1}{1944} (1656 L_\pi + 576 L_\pi^2 + (2285 + 54 \zeta_2)) t
          - \dfrac{1}{3} ((2 - 3 \zeta_2))  \dfrac{1}{t} \Bigg)\,,
\end{align}
\begin{align}
\Pi^{C\,I=1}_V &=
       + J_q^{(1)}(t) \left(  - \dfrac{4}{3} t^2 r^q_{V2}
       +  t    \dfrac{4}{3} (4 r^q_{V2} - r_{V1}^q)
       +  \dfrac{16}{3} r_{V1}^q \right)
       - \dfrac{4}{9}t^2 \left(r_{V2}^q + 3 r_{V2 }^q L_\pi \right) 
\nonumber\\&
       + t    \dfrac{4}{9} \left[3 \left(6 r_{V2}^q - r_{V1}^q + 12 c_{56}^q - 24 c_{50}^q\right) L_\pi
        -   r_{V1}^q - 36 l_4^q c_{56}^q\right]
\nonumber\\&
       +  4 (2 r_{V1}^q + 16 c_{53}^q - 8 c_{50}^q + 32 c_{47}^q - 16 c_{46}^q + 
      8 c_{44}^q + 48 c_{34}^q + 2 c_{33}^q - 3 c_{32}^q - 3 c_{31}^q
\nonumber\\&\hspace*{1cm}
      + 4 c_{30}^q - 12 c_{29}^q - 
      16 c_{6}^q) L_\pi
\nonumber\\&    
      - 2(8 c_{44}^q + 2 c_{33}^q - 3 c_{32}^q - 3 c_{31}^q + 32 l_4^q c_{34}^q
       - 32 l_3^q c_{34}^q)\,.
\end{align}
This we have simplified, as was done in \cite{Lellouch:2025rnz}, using the combinations that show up in the pion vector formfactor defined in \cite{Bijnens:1999hw,Bijnens:1998fm}:
\begin{align}
  r^q_{V1} &=  -16 c_{6}^q-4 c_{35}^q-8 c_{53}^q\,,
    \nonumber\\
  r^q_{V2} &= -4 c_{51}^q+4 c_{53}^q\,.
\end{align} 
\begin{align}
\Pi_V^{L\,I=1} &=
       J_q^{(1)}(t)^2 \Bigg[  - \dfrac{1}{9} t^2 (2 l_6^q - l_2^q + 2 l_1^q)
       + t   \dfrac{2}{9} (8 l_6^q + l_4^q - 4 l_2^q + 8 l_1^q)
\nonumber\\&\hspace*{1.9cm}
       - \dfrac{16}{9} (2 l_6^q + l_4^q - l_2^q + 2 l_1^q)
       +  \dfrac{1}{t}    \dfrac{32}{9} l_4^q \Bigg]
\nonumber\\&
       + J_q^{(1)}(t) \Bigg\{   - \dfrac{2}{27}t^2 [(2 l_6^q + 9 (l_6^q)^2 - l_2^q + 2 l_1^q)
          + 3 (2 l_6^q - l_2^q + 2 l_1^q) L_\pi]
\nonumber\\&\hspace*{1.7cm}
         - \dfrac{4}{27}t [3 (2 l_6^q - l_4^q + 5 l_2^q - 10 l_1^q) 
         L_\pi - (4 l_6^q + 18 (l_6^q)^2 + l_4^q + 18 l_4^q l_6^q - 2 l_2^q + 4 l_1^q)]
\nonumber\\&\hspace*{1.7cm}
       +  \dfrac{16}{27} [3 (6 l_6^q - l_4^q + 3 l_2^q - 6 l_1^q) L_\pi - 
         (l_4^q + 18 l_4^q l_6^q)] \Bigg\}
\nonumber\\&
         - \dfrac{t^2}{81} [6 (2 l_6^q + 9 (l_6^q)^2 - l_2^q + 2 l_1^q) L_\pi + 
         (2 l_6^q + 18 (l_6^q)^2 - l_2^q + 2 l_1^q) + 9 (2 l_6^q - l_2^q + 2 l_1^q) 
         L_\pi^2]
\nonumber\\&
        - \dfrac{2t}{81} [6 (6 l_6^q - 27 (l_6^q)^2 - l_4^q - 18 l_4^q l_6^q + 3 
         l_2^q - 6 l_1^q) L_\pi + 9 (12 l_6^q - l_4^q + 6 l_2^q - 12 l_1^q) L_\pi^2
\nonumber\\&\hspace*{11mm}
          - (
         l_4^q + 36 l_4^q l_6^q)]
\nonumber\\&
       + \dfrac{2}{3} [6 (6 l_6^q - 12 l_5^q + l_2^q - 2 l_1^q) L_\pi^2 - 2 (12 l_4^q 
      l_6^q - 24 l_4^q l_5^q + 2 l_2^q + l_1^q) L_\pi + (2 l_2^q + l_1^q)]\,,
\end{align}
\begin{align}
\Pi_V^{\zeta\,I=1} &=
        \dfrac{1}{139968}t^2 ( - 5508 L_\pi - 1728 L_\pi^3 + 20245 - 3888 \zeta_2   ) 
\nonumber\\&
       - \dfrac{t}{23328} ( - 30420 L_\pi + 17280 L_\pi^2 + 5184 L_\pi^3 + (
         55511 + 2592 \zeta_3 - 25920 \zeta_2)) 
\nonumber\\&
        - \dfrac{1}{3888} (50616 L_\pi - 29808 L_\pi^2 + 65195 - 1872 \zeta_3 + 19008 \zeta_2)
       +    \dfrac{1}{27} \dfrac{1}{t} (1216 + 6 \zeta_3 - 9 \zeta_2)\,.
\end{align}
These are in total agreement with \cite{Lellouch:2025rnz}.
 
 The checks we have performed are:
 \begin{itemize}
  \item All non-local divergences cancel.
  \item The $\mu$-dependence cancels when the LECs are varied as in \cref{sec:mudependence}.
  \item All diagrams were constructed using a diagram generator and by hand.
  \item Different parametrizations for the pions agree.
 \end{itemize}

\section{Conclusions}
\label{sec:conclusions}

In this work we have confirmed in an independent calculation, but using the integrals derived there, the results of \cite{Lellouch:2025rnz} for the vector two-point function of \cref{eq:defVtwopoint}. In addition we have derived the equivalent expressions for the scalar two-point function of \cref{eq:defStwopoint}. As a byproduct we have checked as described in \cref{sec:integrals} also many of the intermediate equations for the integrals of \cite{Lellouch:2025rnz}.

Work is in progress with (some of) the authors of \cite{Lellouch:2025rnz} to also include the remaining two-point functions, pseudo-scalar and axial-vector. Numerical work is deferred to that paper.

\section*{Acknowledgements}
I thank Mattias Sjö for checking a number of misprints in \cite{Lellouch:2025rnz} and thank all of the authors of that paper for many discussions over the course of their work.

\bibliographystyle{JHEP}
\bibliography{refs}
\end{document}